\documentclass[11pt]{article}
\usepackage[T1]{fontenc}
\usepackage[utf8]{inputenc}
\usepackage{lmodern}
\usepackage[a4paper,margin=2.5cm]{geometry}
\usepackage{microtype}
\usepackage{graphicx}
\usepackage{booktabs}
\usepackage{tabularx}
\usepackage{amsmath}
\usepackage{textcomp}
\usepackage[font=small,labelfont=bf]{caption}
\usepackage[hidelinks]{hyperref}
\usepackage{xurl}

\newcommand{\affiliation}{Department of Biomedical Engineering, University of California, Davis, USA}
\newcommand{\email}{\href{mailto:hharb@ucdavis.edu}{hharb@ucdavis.edu}}

\newcommand{\site}{\url{https://harbhussein.github.io/medical-physics-labs/}}
\newcommand{\repo}{\url{https://github.com/harbhussein/medical-physics-labs}}

\hypersetup{pdftitle={Medical Physics Labs: seven interactive browser-based laboratories from first principles to imaging, radiation protection and radiotherapy},pdfauthor={Hussein Harb}}

\title{\textbf{Medical Physics Labs: seven interactive browser-based laboratories from first principles to imaging, radiation protection and radiotherapy}}
\author{Hussein Harb, PhD\\[4pt]\small \affiliation\\ \small \email}

\begin{document}
\maketitle

\begin{abstract}
\noindent
Medical Physics Labs is a free, bilingual collection of seven interactive laboratories for teaching medical physics. It includes 150 stations in English and French, covering first principles, PET and SPECT, CT, MRI, ultrasound, occupational dose in interventional radiology, and radiotherapy. Students can vary a parameter and observe its effect through animations, numerical readouts, and graphs. Six laboratories also include interactive three-dimensional views of the equipment, patient, and room. Each laboratory is a standalone HTML file that runs in a browser and works offline.

We describe the physical models and their numerical verification. All 149 built-in checks passed in the released version. The checks compare selected results with reference data, analytical solutions, or separate calculations. The X-ray tube model, which includes the anode heel effect, was also compared with SpekPy~2.5.4. Across 136 positions in eight beam geometries excluded from tuning, the normalized air-kerma profiles had a root-mean-square difference of 1.92 percentage points and a maximum absolute difference of 6.18 percentage points. Across 15 additional filtration cases, the maximum absolute relative difference in half-value layer was 2.35\%. The laboratories are intended for teaching. Independent expert review and evaluation of student learning remain future work.
\end{abstract}

\section{Introduction}

Medical physics joins abstract ideas, such as attenuation, precession and counting statistics, to machines that students may see only briefly during their training. Interactive simulation is a natural bridge between the two. In science teaching generally, active learning improves examination results compared with lecturing alone~\cite{freeman2014}, and simulations can strengthen conventional instruction~\cite{wieman2008,rutten2012}.

In research, simulation is already central to the field. Monte Carlo codes follow particles one by one through a patient or a detector and are used to design scanners, estimate dose and test new methods. A widely known open-source example is GATE, developed by the OpenGATE collaboration on top of Geant4. Its version 10 is controlled from Python, and its architecture supports applications from positron emission tomography to radionuclide therapy~\cite{sarrut2026,krah2026}. In X-ray imaging, for example, Monte Carlo simulation has served to study the dose that staff receive from scattered radiation~\cite{abdelrahman2020,almen2021}. These tools aim at accuracy. They must be installed and scripted, and a result can take long to compute. A beginner has a different need: to move a slider and see at once what changes, and why.

Several teaching simulators address this need for medical imaging. Dikshit et al.\ described an online system with simulations of several imaging techniques~\cite{dikshit2005}. Papamichail et al.\ built a web course on image reconstruction and processing, with computation by MATLAB modules on a server~\cite{papamichail2014}. Kengyelics et al.\ developed X-ray production and projection tools that depend on the MATLAB runtime, and compared predicted contrast with measurements~\cite{kengyelics2018}. For MRI, Trece\~no-Fern\'andez et al.\ presented a web-based simulator~\cite{treceno2019}, and T\"onnes et al.\ moved the computation into the browser~\cite{tonnes2023}. Physics simulations and learning pages have also been distributed as single HTML files, with emphasis on checking them against known results~\cite{benzion2025,dao2026}. A student who wants to go from the atom to the treatment room must still combine several tools, each with its own interface and requirements.

We built Medical Physics Labs to cover this path in one consistent form. This paper describes what the laboratories contain (Sections~\ref{sec:design} and~\ref{sec:labs}), how they work (Section~\ref{sec:impl}) and how they were tested (Section~\ref{sec:verif}).

\section{Overview and design}
\label{sec:design}

\subsection{Seven laboratories, one path}

Table~\ref{tab:labs} lists the laboratories. They are meant for students and recent graduates in medical physics, and for teachers who want a live demonstration. Foundations Lab comes first and builds the ideas from the atom up, before any machine appears. Its last station is a map that shows where each idea returns in the other laboratories. The other six can be taken in any order. The complete list of stations is given in the Appendix.

\begin{table}[t]
\centering
\caption{The seven laboratories in the released version. ``Checks'' are the physics tests that a user can run inside each file (Section~\ref{sec:verif}).}
\label{tab:labs}
\small
\begin{tabularx}{\textwidth}{@{}l>{\raggedright\arraybackslash}Xrrr@{}}
\toprule
Laboratory & Topic & Stations & Checks & Size (MB)\\
\midrule
Foundations Lab & First principles: atoms, decay, X-ray production, interactions, counting, dose, spin, image quality & 18 & 22 & 0.50\\
Coincidence Lab & PET and SPECT, from the decay to the reconstructed image & 37 & 34 & 0.75\\
Attenuation Lab & CT, from the X-ray tube to dose and photon counting & 18 & 22 & 0.57\\
Resonance Lab & MRI, from one precessing proton to the image and hardware & 23 & 25 & 0.57\\
Echo Lab & Ultrasound: echoes, beams, artefacts, Doppler, elasticity & 17 & 15 & 0.51\\
Scatter Lab & Staff dose and scatter in interventional radiology & 14 & 8 & 0.64\\
Beam Lab & Radiotherapy: beams, planning, eleven treatment machines, safety & 23 & 23 & 0.64\\
\midrule
Total & & 150 & 149 & 4.18\\
\bottomrule
\end{tabularx}
\end{table}

\subsection{Anatomy of a station}

A station treats one idea. All laboratories share the same layout, so a student learns it once (Figs.~\ref{fig:station} to~\ref{fig:beam} show one station from each). Each station has:

\begin{itemize}
\item a title and a one-line message;
\item an animated scene, with a stated time scale when events are slowed down;
\item a few controls, with one main slider that carries the idea;
\item a short explanation whose numbers follow the settings;
\item live readouts and one or two graphs;
\item presets that lead directly to an instructive case;
\item a ``reveal'' button that shows what is normally hidden;
\item a prediction question with an explained answer.
\end{itemize}

A panel of notes gives the equations, constants, sources and assumptions of each laboratory, so that a reader can see what is computed and what is only illustrated. A guided tour links the stations. The whole interface, including the explanations, switches between English and French, and between a beginner and an advanced text.

\subsection{Rooms, machines and patients in three dimensions}

\begin{figure}[t]
\centering
\includegraphics[width=\textwidth]{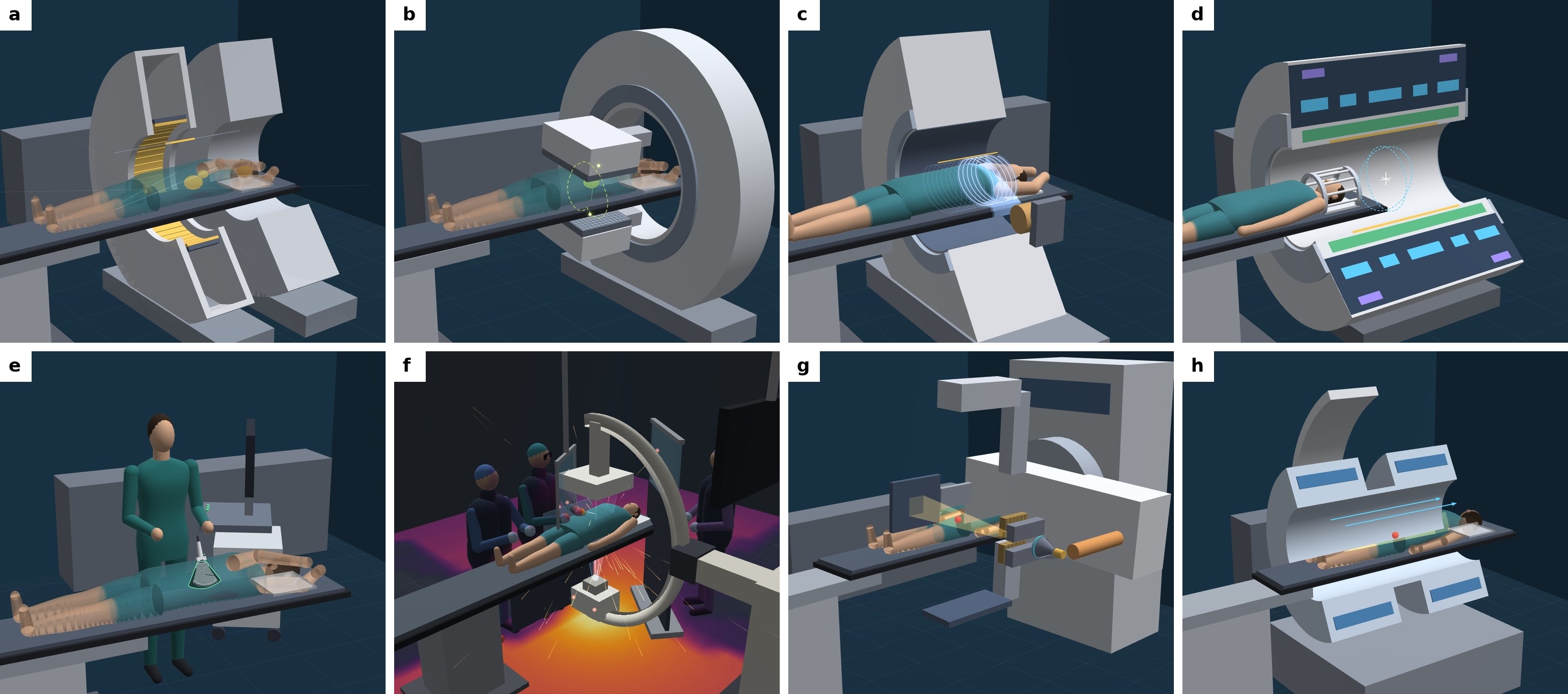}
\caption{Rooms from six of the laboratories, drawn live in the browser: (a)~PET/CT, (b)~SPECT, (c)~CT with the helical path, (d)~MRI, (e)~ultrasound, (f)~interventional radiology with the dose map on the floor, (g)~C-arm linear accelerator, (h)~MR-linac. Several machines are cut open. All rooms are schematic and do not represent commercial products.}
\label{fig:rooms}
\end{figure}

Students often learn the equations of a machine before they have stood next to it. Six laboratories therefore include the examination or treatment room in three dimensions, which can be turned and viewed from any side (Fig.~\ref{fig:rooms}). The rooms are used to teach positioning: for example, what happens to the CT dose when the couch is too low, to an MR image when the knee is far from the isocentre, or to a treatment when the patient is shifted. Several machines can be opened to show the tube, the detectors, the magnet or the beam path. The rooms are schematic and the patients are invented shapes. No patient data are used anywhere.

\section{The laboratories}
\label{sec:labs}

\subsection{Foundations Lab: first principles}

The first laboratory assumes no previous course in medical physics. It opens with the atom: electron shells, binding energies and the characteristic X-rays released when a vacancy is filled. It then treats the photon family from radio waves to gamma rays, the nucleus, and radioactive decay, including the growth of $^{99m}$Tc from $^{99}$Mo in a generator. Charged particles follow, with the rise of energy loss at the end of a proton's path.

\begin{figure}[t]
\centering
\includegraphics[width=\textwidth]{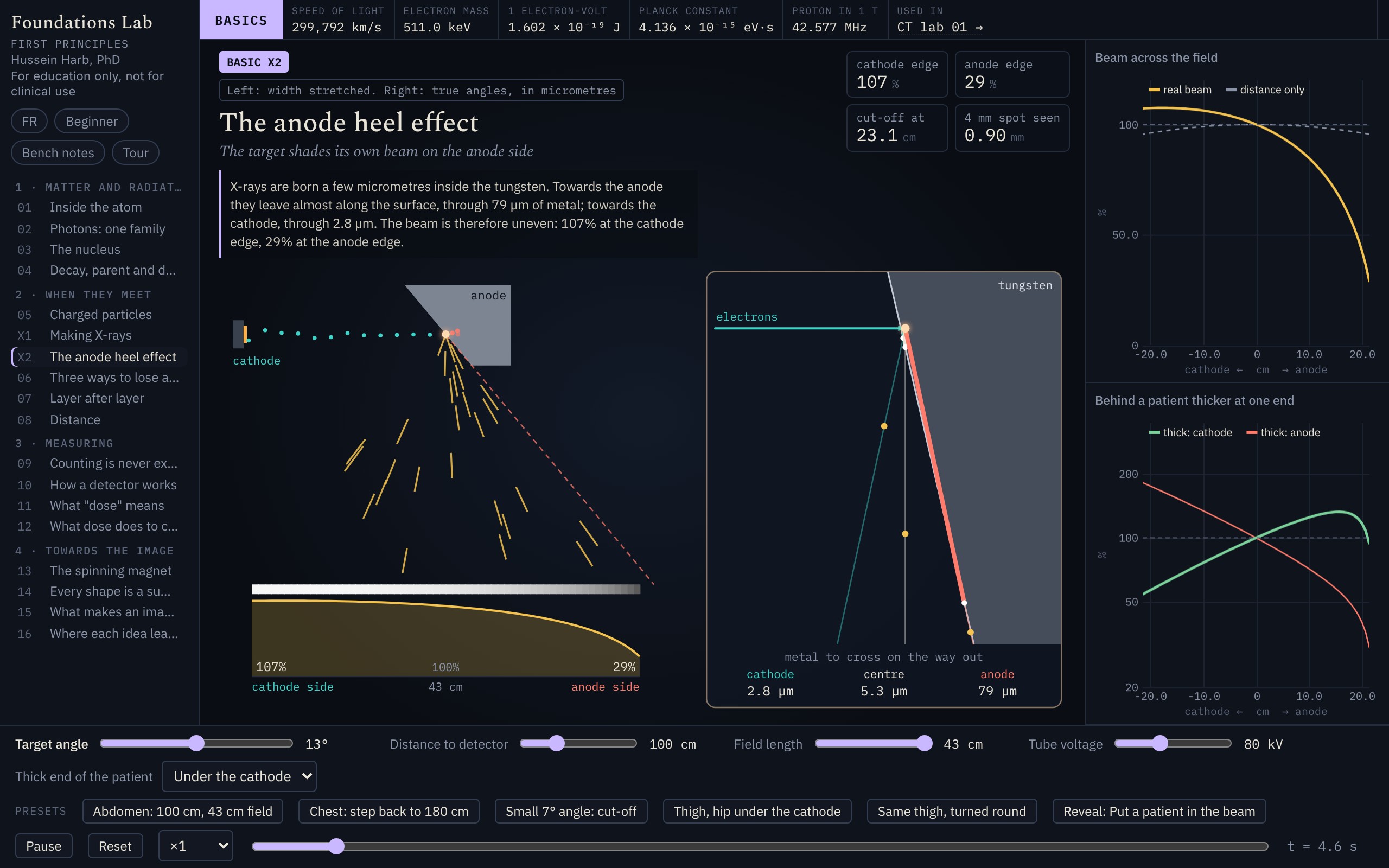}
\caption{The complete interface of one station: the anode heel effect in Foundations Lab. Left, the beam from the target to the detector, with the width stretched for clarity. Right, the magnified target with true angles, which shows the cause: photons leaving towards the anode cross much more tungsten (here 79~\textmu m) than those leaving towards the cathode (2.8~\textmu m).}
\label{fig:station}
\end{figure}

Two stations show how X-rays are made. The first builds the tube spectrum from braking radiation and the tungsten K~lines, and lets the student change the voltage and the filter. The second explains the anode heel effect (Fig.~\ref{fig:station}). Photons are born slightly below the surface of the target. Those that leave towards the anode cross more tungsten than those that leave towards the cathode, so the beam is weaker and harder on the anode side. The student can change the target angle, the distance and the field length, and see the usual advice to place the thicker part of the patient under the cathode. Previous work has tackled the anode heel effect from several sides: its influence on patient dose~\cite{fung2000} and on image quality~\cite{kusk2021}, its correction in digital detectors~\cite{yu2013}, and its modelling in Monte Carlo simulations~\cite{harb2025heel}.

The middle part covers the three ways in which a photon is lost (photoelectric absorption, Compton scattering and pair production), exponential attenuation, the inverse-square law and the Poisson statistics of counting. The last part introduces detectors, absorbed, equivalent and effective dose, and cell survival with the linear-quadratic model,
\begin{equation}
S = e^{-n(\alpha d+\beta d^2)},
\end{equation}
for $n$ sessions of dose $d$. It closes with three ideas needed for imaging: the precession of a magnet in a field, the description of any shape as a sum of waves, and the Rose criterion for the visibility of a small object in noise.

\subsection{Coincidence Lab: PET and SPECT}

The largest laboratory follows a tracer from its decay to a number in an image. In PET, the student sees the positron's short flight, the two 511~keV photons and their small deviation from a straight line, their absorption in a crystal and their pairing within a time window. Time of flight is presented through the position estimate and its uncertainty, $\Delta x = c\,\Delta t/2$. Attenuation correction can be switched on and off, and scattered and random coincidences are shown apart from the true ones.

\begin{figure}[t]
\centering
\includegraphics[width=\textwidth]{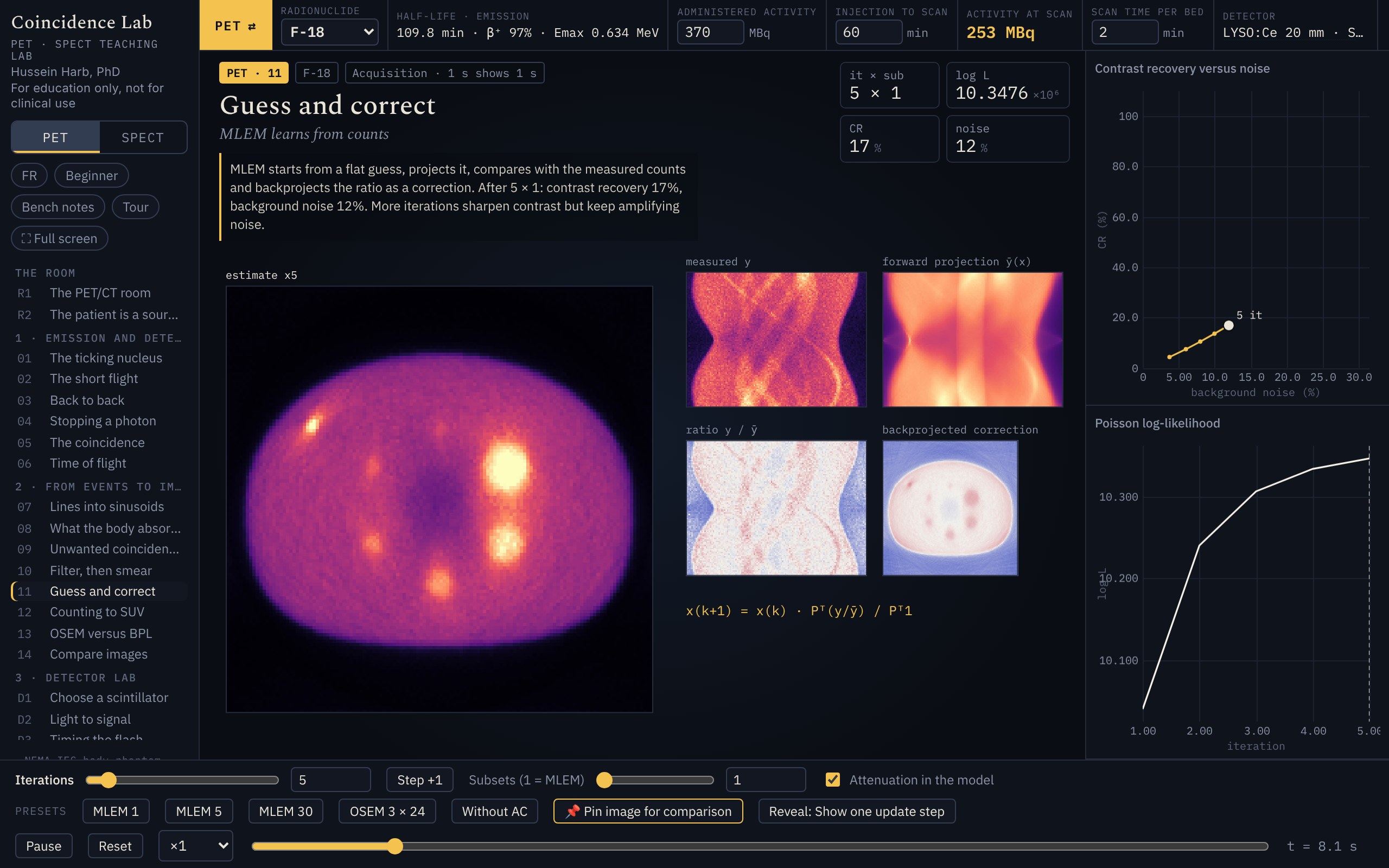}
\caption{A station of Coincidence Lab: image reconstruction in PET. The estimate after five MLEM iterations is shown with the measured data, the projection of the estimate, their ratio and the resulting correction. The graphs follow contrast against noise, and the likelihood, from one iteration to the next.}
\label{fig:pet}
\end{figure}

The images are reconstructed live. The laboratory offers filtered backprojection, maximum-likelihood expectation maximisation (MLEM), in which the image $\lambda$ is updated by
\begin{equation}
\lambda_j \leftarrow \frac{\lambda_j}{\sum_i P_{ij}}\sum_i P_{ij}\,\frac{y_i}{\bar y_i},
\end{equation}
its ordered-subsets version, and a penalised method with a relative-difference prior. Here $y_i$ are the measured counts, $\bar y_i$ those expected from the current image, and $P_{ij}$ the probability that a decay in pixel $j$ is seen in line $i$. Fig.~\ref{fig:pet} shows one step: data, projection, ratio and correction.

The SPECT path covers the collimator and its trade-off between resolution and sensitivity, the Anger camera, photopeaks and scatter windows, the orbit, attenuation, quantitative reconstruction, dose estimates in $^{177}$Lu therapy and imaging of $^{90}$Y. A detector section lets the student choose a scintillator, follow its light, time the flash and assemble a complete scanner or gamma camera, including a cadmium zinc telluride camera. Final stations compare two reconstructions side by side.

\subsection{Attenuation Lab: CT}

\begin{figure}[t]
\centering
\includegraphics[width=\textwidth]{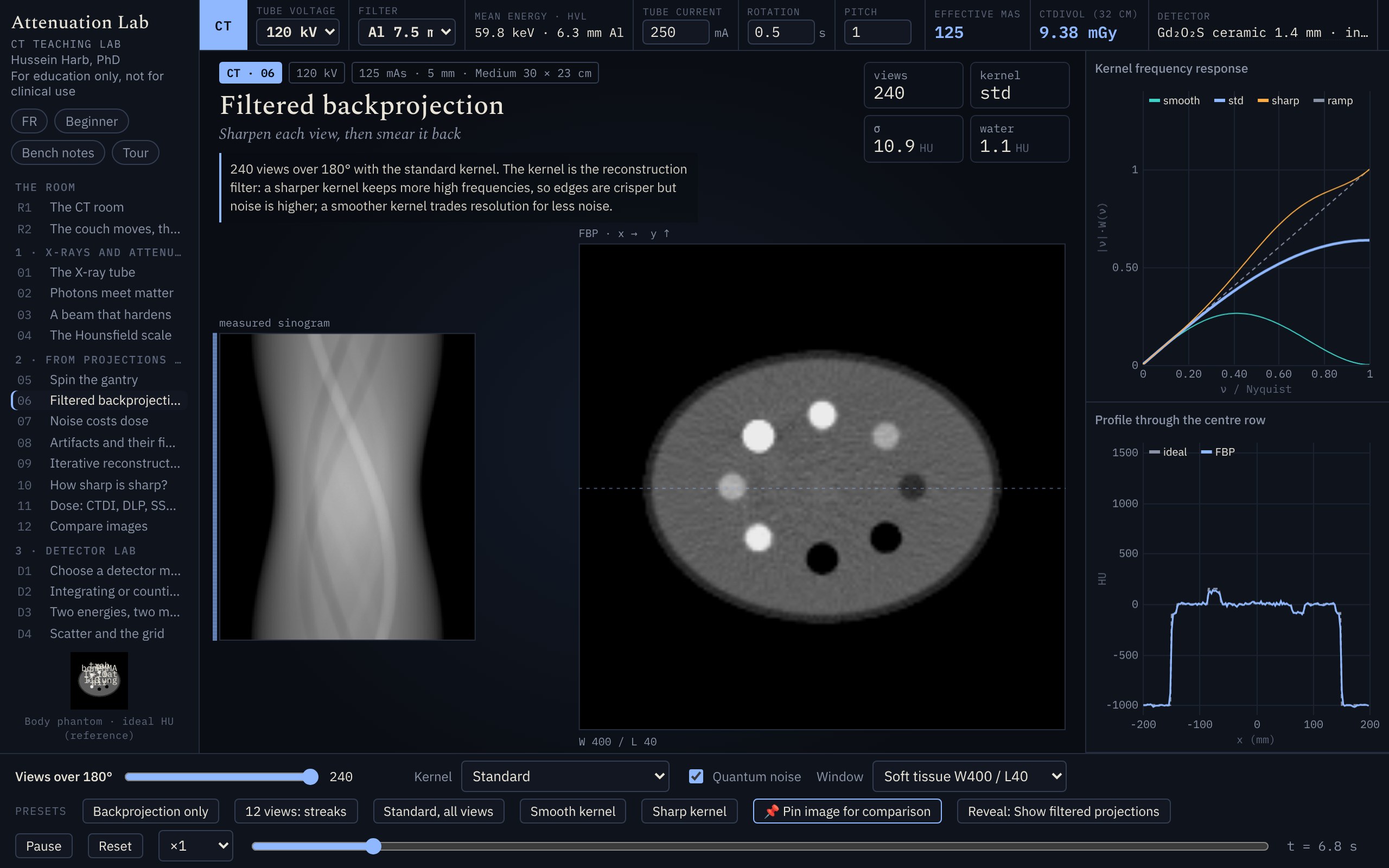}
\caption{A station of Attenuation Lab: filtered backprojection. The measured sinogram, the reconstructed body phantom, the frequency response of the available kernels, and a profile through the centre of the image.}
\label{fig:ct}
\end{figure}

This laboratory follows the beam. It starts with the tube spectrum, its filtration and its hardening in the patient, and then defines the Hounsfield scale. The student turns the gantry and watches projections become a sinogram, and the sinogram become an image by filtered backprojection with a choice of kernels and numbers of views (Fig.~\ref{fig:ct}). The simulated acquisition uses a full spectrum in 4~keV groups, with photon noise and electronic noise, on a two-dimensional body phantom with inserts of known composition.

One station gathers the common artefacts and their remedies: cupping and streaks from beam hardening, metal, rings, too few views, photon starvation and scatter. Others treat noise against dose, iterative reconstruction, spatial resolution, and the dose quantities used in practice: the volume CT dose index, the dose--length product and the size-specific dose estimate. The detector section compares energy-integrating with photon-counting detectors, including pile-up and charge sharing, and separates iodine from water with two energies. The room stations show table height, the helical path and pitch.

\subsection{Resonance Lab: MRI}

The MRI laboratory begins with one proton, whose precession frequency is proportional to the field, and the very small excess of protons aligned with it. Radiofrequency pulses, free induction decay, spin echoes and recovery follow. The pulses are computed by integrating the Bloch equations step by step, so an off-resonance or imperfect pulse behaves as it should.

\begin{figure}[t]
\centering
\includegraphics[width=\textwidth]{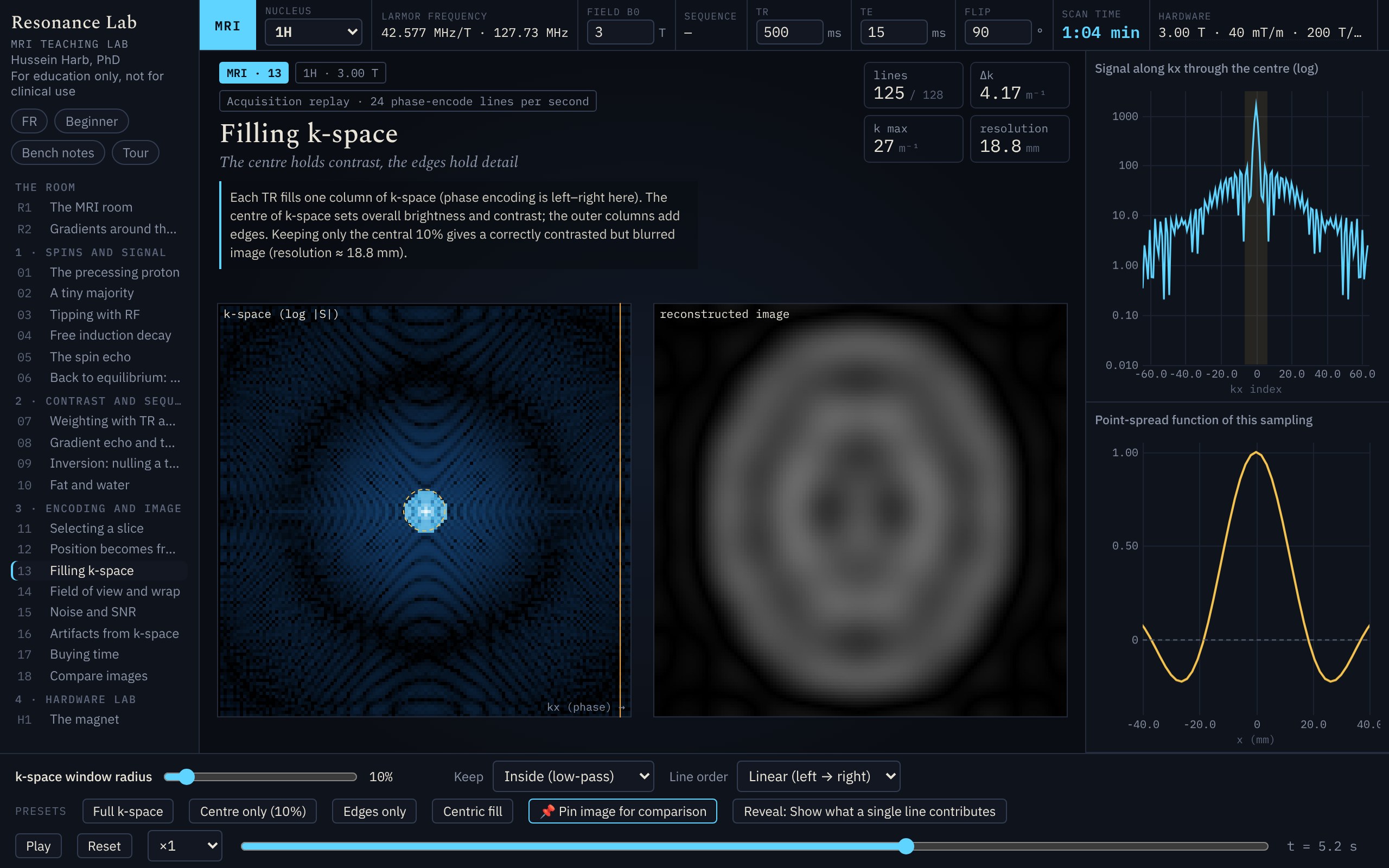}
\caption{A station of Resonance Lab: filling k-space. Only the central 10\% of k-space is kept here. The overall brightness of the synthetic head remains, but the fine detail is lost. The lower graph shows the corresponding point-spread function.}
\label{fig:mri}
\end{figure}

Contrast is taught by changing the repetition and echo times on a synthetic head, and then through gradient echoes, inversion recovery and the separation of fat and water. For a spoiled gradient echo, for example, the signal is
\begin{equation}
S = \rho\,\frac{\sin\alpha\,(1-E_1)}{1-E_1\cos\alpha}\,e^{-T_E/T_2^*},\qquad E_1=e^{-T_R/T_1},
\end{equation}
with proton density $\rho$ and flip angle $\alpha$, and the student can search for the Ernst angle by hand. The encoding section covers slice selection, frequency and phase encoding, and k-space, which is the true Fourier transform of the phantom. Removing its edges or its centre shows at once what each part contributes (Fig.~\ref{fig:mri}). Wrap, noise, artefacts, echo trains, partial Fourier and parallel imaging complete the path. Hardware stations treat the magnet and its stray field, the gradients, the coils and the specific absorption rate.

\subsection{Echo Lab: ultrasound}

\begin{figure}[t]
\centering
\includegraphics[width=\textwidth]{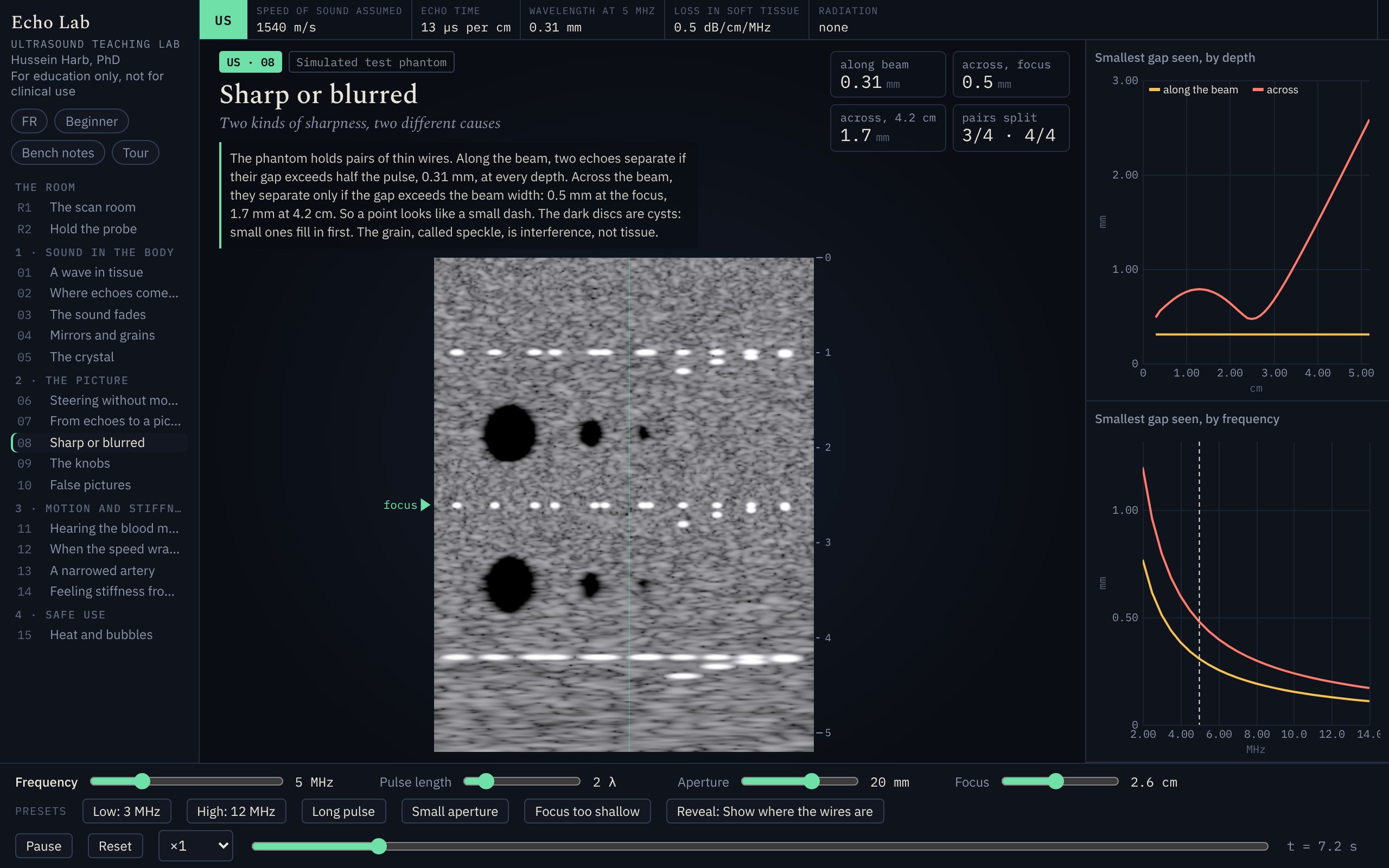}
\caption{A station of Echo Lab: resolution along and across the beam. The simulated phantom contains pairs of wires at decreasing distances and cysts of decreasing size. Wires are separated best across the beam at the focus.}
\label{fig:us}
\end{figure}

Ultrasound uses neither ionising radiation nor a magnet, and it is taught with the same approach. The first stations explain the wave, the reflection at a boundary between two impedances, the loss with depth and frequency, refraction, and the crystal that sends and listens. The next group builds the image: an array that steers and focuses without moving, the conversion of time into depth at 1540~m/s, resolution along and across the beam, gain and other settings, and the false pictures that arise when the machine's assumptions fail. Images are simulated from random scatterers blurred by the pulse and the beam, which produces realistic speckle (Fig.~\ref{fig:us}).

The motion section covers the Doppler shift, which can be heard as well as seen, the aliasing limit, flow through a narrowed artery, and stiffness from the speed of shear waves. A last station explains the mechanical and thermal indices and their limits. The room stations teach how to hold the probe.

\subsection{Scatter Lab: staff dose in interventional radiology}

\begin{figure}[t]
\centering
\includegraphics[width=\textwidth]{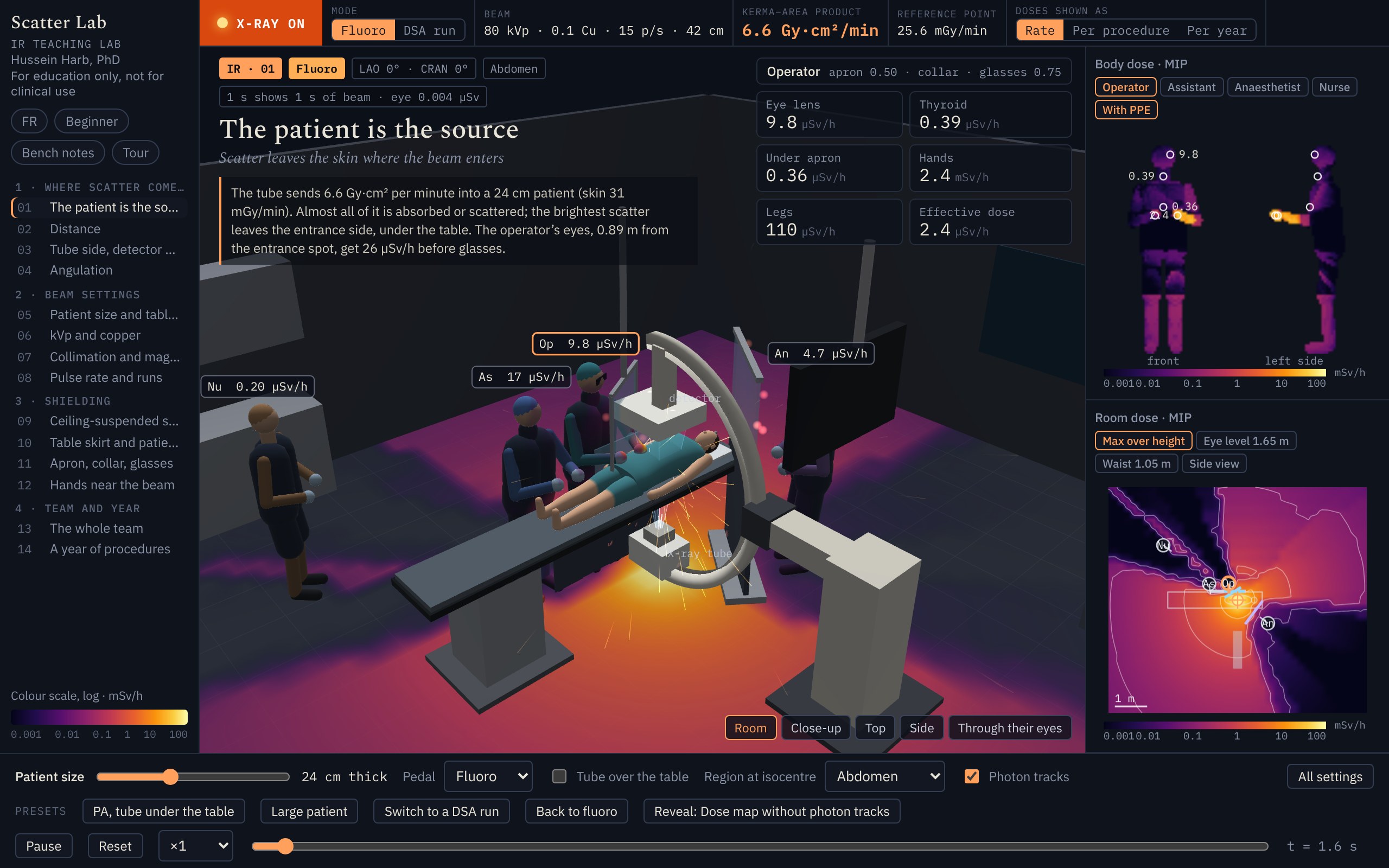}
\caption{A station of Scatter Lab: the patient as the source of scatter. The dose rate is shown on the floor of the room, for each member of the team, on the body of the operator and on a map seen from above.}
\label{fig:scatter}
\end{figure}

In an interventional room the patient becomes the source of radiation for the team. This laboratory is built around one three-dimensional room with a C-arm, a patient and four staff members, who can be moved. The dose rate from scattered radiation is recomputed for the room, and for the body of the chosen person, as the settings change (Fig.~\ref{fig:scatter}).

The scatter at a point $P$ is summed over points $i$ in the irradiated part of the patient,
\begin{equation}
G(P) = C\sum_i \frac{w_i\,f(\theta_i)\,e^{-\mu_s L_i}\,T_i}{r_i^2},
\end{equation}
where $w_i$ is the strength of the source point, $f$ the angular distribution based on the Klein--Nishina formula, $L_i$ the path out of the patient, $T_i$ the transmission through shields and other people, and $r_i$ the distance. The constant $C$ is set once, to 2~\textmu Gy per Gy\,cm$^2$ at 1~m. The stations then take one factor at a time: distance, tube side, angulation, patient size, voltage and copper filtration, collimation, pulse rate, the ceiling shield, the table skirt, aprons and glasses, hands near the beam, and the dose of a whole year of procedures.

Several previous works have addressed this topic. Monte Carlo simulations have been used to study how staff dose depends on the working conditions~\cite{abdelrahman2020} and to estimate the personal dose of staff in a clinical setting~\cite{almen2021}. Other works aimed at fast estimates or at making scattered radiation visible to the team, for instance with ray casting~\cite{alnewaini2017}, augmented reality~\cite{loyrodas2015}, or a room display that also serves for training in virtual reality~\cite{troville2023}. More recently, learned models trained on Monte Carlo data have been proposed for the scattered radiation in the room~\cite{troville2021,maul2022,harb2025room} and for the dose to the physician's body~\cite{harb2026body,harb2026physician} and upper limbs~\cite{harb2026limb}. Scatter Lab has a different aim, which is to teach. It does not use the models or data of these works, but simpler physics that a student can follow step by step, and its absolute doses are correspondingly approximate.

\subsection{Beam Lab: radiotherapy}

\begin{figure}[t]
\centering
\includegraphics[width=\textwidth]{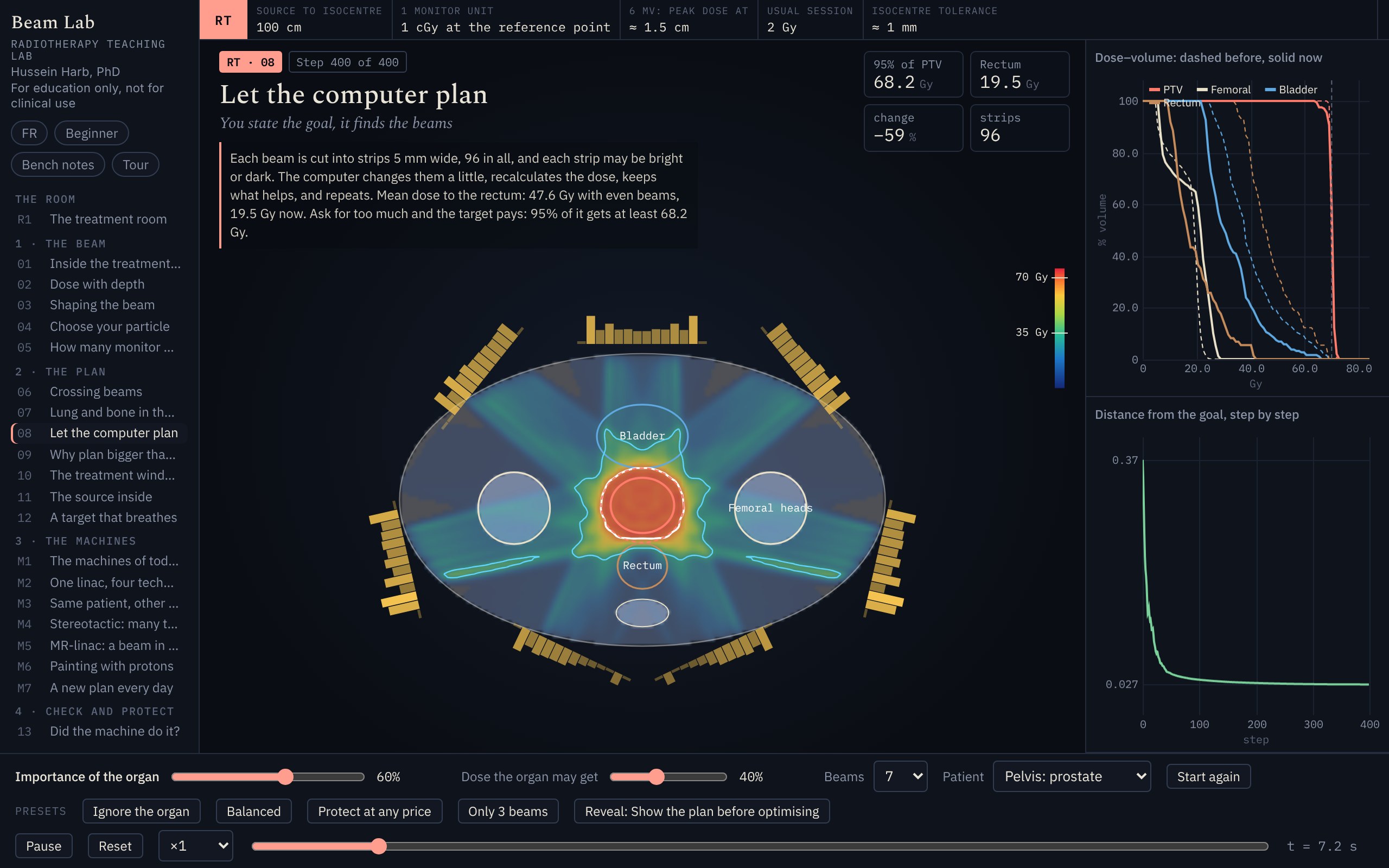}
\caption{A station of Beam Lab: plan optimisation. Seven beams, cut into strips of adjustable strength, treat a pelvic target. The dose--volume curves compare the plan before (dashed) and after (solid) optimisation, and the lower graph shows the distance from the goal at each step.}
\label{fig:beam}
\end{figure}

The last laboratory moves from imaging to treatment. The first group covers the treatment head, dose with depth, beam shaping by a multileaf collimator, the choice between photons, electrons and protons, and the calculation of monitor units. The second group builds a plan: crossing beams, corrections for lung and bone, and an optimiser that adjusts the beam strips step by step to spare the organs (Fig.~\ref{fig:beam}). Safety margins are explained with the recipe of van Herk et al.~\cite{vanherk2000},
\begin{equation}
M = 2.5\,\Sigma + 0.7\,\sigma,
\end{equation}
for systematic and random errors $\Sigma$ and $\sigma$. The student can see why the two kinds of error do not count equally. Fractionation, brachytherapy and breathing motion follow.

A section on machines presents eleven of them, from the cobalt unit to the MR-linac, proton therapy and intraoperative units, and compares several on the same invented patient. It includes volumetric modulated arcs~\cite{otto2008}, stereotactic beams, scanned proton spots, daily adaptation, and the curved paths of electrons in the magnetic field of an MR-linac~\cite{raaijmakers2005}. The last stations treat the gamma test for plan verification~\cite{low1998}, machine calibration and the shielding of the bunker.

\section{Implementation}
\label{sec:impl}

Each laboratory is a single HTML file written in plain JavaScript, HTML and CSS. Graphs and two-dimensional scenes use the Canvas interface of the browser, and the three-dimensional rooms use WebGL. There is no external library, and fonts are embedded. The files contain no code that contacts a server, so a laboratory that has been downloaded runs without a connection. The public site is a set of static files on GitHub Pages, with a home page that presents the seven laboratories and lets the user open or download each one.

All results are computed when a control moves; no images or results are stored in advance. The models are simplified textbook physics: exponential attenuation with tabulated coefficients~\cite{nist_xray}, Kramers' law for the continuous X-ray spectrum~\cite{kramers1923}, the Bloch equations, a simplified proton Bragg curve after Bortfeld~\cite{bortfeld1997}, and Monte Carlo sampling of single photons or electrons where chance is the point of the station. Random numbers come from seeded generators, so the same settings give the same result, and a teacher can reproduce a demonstration exactly.

\section{Verification}
\label{sec:verif}

\subsection{Checks inside the laboratories}

A smooth and plausible curve can still be wrong, and a student cannot see the difference. Each laboratory therefore includes a panel of physics checks. A user opens the notes and runs them; each check recomputes a quantity with the same functions that drive the stations, compares it with an expected value and tolerance, and prints both. The checks are of four kinds.

\begin{itemize}
\item \textbf{Against reference values}, such as proton ranges from PSTAR~\cite{pstar} or the dose rate constant of AAPM Task Group~108~\cite{madsen2006}.
\item \textbf{Against closed-form results}, such as the Rabi formula for an off-resonance pulse or the Ernst angle.
\item \textbf{Between independent calculations}, such as a Monte Carlo sinogram against an expected-value sinogram.
\item \textbf{Of internal consistency}, such as energy conservation at a boundary, or identical results from identical seeds.
\end{itemize}

We ran every check in the released version (repository commit \texttt{90ff95a}) in a headless Chromium browser on 16~December 2026. All 149 passed, in about 18~s in total. Table~\ref{tab:checks} gives examples.

\begin{table}[t]
\centering
\caption{Examples of the checks, with values printed by the released version. Entries marked $\dagger$ use parameters fitted to, or taken from, the reference, so they confirm the implementation and are not independent tests.}
\label{tab:checks}
\small
\begin{tabularx}{\textwidth}{@{}l>{\raggedright\arraybackslash}Xll@{}}
\toprule
Laboratory & Quantity & Laboratory value & Expected\\
\midrule
Foundations & Proton range in water, 70 / 150~MeV & 4.06 / 15.64~cm & 4.08 / 15.77~cm (PSTAR)\\
Foundations & Klein--Nishina cross-section, 511~keV & 0.2865~b & 0.2866~b\\
Coincidence & Dose rate at 1~m, 370~MBq of $^{18}$F after 60~min$^\dagger$ & 23.3~\textmu Sv/h & 23.3~\textmu Sv/h (TG-108)\\
Coincidence & Time-of-flight width for 214~ps, sampled & 32.25~mm & 32.1~mm\\
Attenuation & 60~keV photons through 10~cm of water, Monte Carlo & 0.1281 & 0.1276\\
Attenuation & Relative skin dose, 2 / 4 / 6~cm off-centre$^\dagger$ & 1.09 / 1.23 / 1.41 & 1.14 / 1.33 / 1.51~\cite{habibzadeh2012}\\
Resonance & Off-resonance pulse, Bloch integration & 0.998904 & 0.998904 (Rabi)\\
Resonance & Ernst angle, grid search & 7.77\textdegree & 7.77\textdegree\\
Echo & Focal width of a 48-element array at 4~MHz & 1.78~mm & 1.75~mm ($1.2\,\lambda F/D$)\\
Scatter & Scatter ratio from 2~m to 3~m & 2.20 & 2.25 (inverse square)\\
Beam & Depth dose at 10~cm, 6~MV$^\dagger$ & 67.5\% & 67.5\% (BJR-25)\\
Beam & Simulated patients covered by the margin recipe & 90.1\% & 90\%~\cite{vanherk2000}\\
\bottomrule
\end{tabularx}
\end{table}

The checks differ in strength, and the number of checks should not be read as a measure of accuracy. Some tolerances are wide: the off-centre CT dose in Table~\ref{tab:checks} passes with differences of up to 0.10. Some checks only confirm a calibration.

\subsection{X-ray tube model against SpekPy}

To see how far a model can be trusted away from its check points, we examined one in detail. The tube model of Foundations Lab combines Kramers' law, tungsten K~lines, and absorption in the target and filter. For a ray at angle $\varphi$ from the central axis, positive towards the cathode, a photon born at depth $x$ behind a target of angle $\alpha$ crosses a length
\begin{equation}
\ell = x\,\frac{\cos\alpha}{\sin(\alpha+\varphi)}
\end{equation}
of tungsten. This length grows without limit at the anode cut-off, $\varphi=-\alpha$. Photons of energy $E$ are assumed to be born evenly down to the depth at which an electron of initial energy $V$ has slowed to $E$, with a modified Thomson--Whiddington relation, following the approach of Birch and Marshall~\cite{birch1979}:
\begin{equation}
x_{\max}(E) = \frac{V^2-E^2}{c\,V\rho}.
\end{equation}
The constant $c$ was set to 13\,000~keV\,cm$^2$/g by comparison with SpekPy~2.5.4~\cite{poludniowski2021}, and the yield of the K~lines was set from the same source.

Because the model was tuned on SpekPy, we separated the comparison into eight set-ups used for tuning and eight new ones, chosen afterwards. The new set-ups cover target angles of 9 to 20\textdegree, distances of 80 to 150~cm, fields of 25 to 43~cm and 60 to 140~kV, all with 2.5~mm of aluminium. In each set-up the air kerma along the field, relative to the centre, was compared at 17 positions.

\begin{figure}[t]
\centering
\includegraphics[width=\textwidth]{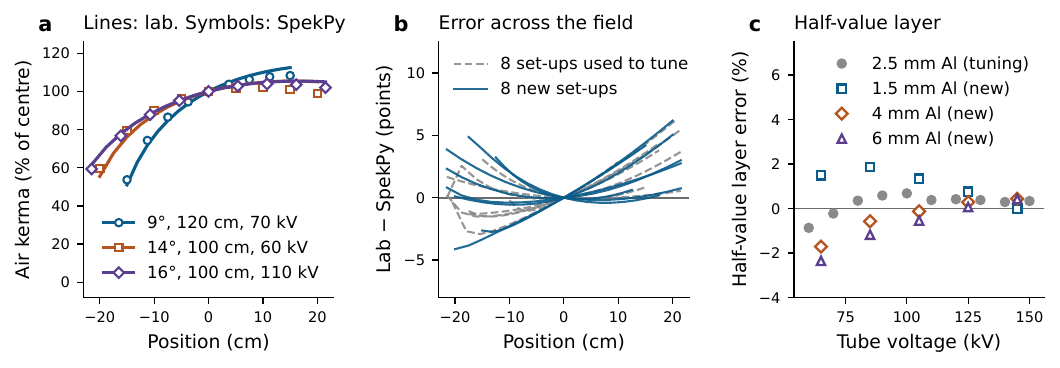}
\caption{X-ray tube model of Foundations Lab against SpekPy~2.5.4. (a)~Air kerma along the field, relative to the centre, for three set-ups not used for tuning; the legend gives the target angle, distance and voltage, and positive positions lie on the cathode side. (b)~Difference along the field for the eight tuning set-ups and the eight new ones. (c)~Relative error of the half-value layer, for the filtration used in tuning and for three others.}
\label{fig:spekpy}
\end{figure}

The root-mean-square difference was 1.8 percentage points for the tuning set-ups and 1.9 for the new ones; the largest difference was 6.2 points in both (Fig.~\ref{fig:spekpy}a,b). The error is systematic: the laboratory overestimates the beam near the cathode edge at lower voltages. Half-value layers agreed within 0.9\% at the tuning filtration from 60 to 150~kV, and within 2.4\% for the other filtrations, 1.5, 4 and 6~mm of aluminium (Fig.~\ref{fig:spekpy}c). This is sufficient to teach the heel effect and beam hardening, but not for dosimetry. SpekPy is itself a model, so this is a comparison between calculations and not a validation against measurement.

\subsection{Errors found during development}
\label{sec:errors}

Reading the code again after the first checks had passed revealed three errors. We report them because they show what such checks can overlook.

\textbf{A test at a point where the error vanishes.} In the CT laboratory, the dose table divided by the helical pitch twice. At a pitch of 1.5 it showed 4.17~mGy where the correct volume CT dose index was 6.25~mGy. At a pitch of 1, where the existing check was made, the two agree.

\textbf{A sign that no check observed.} In the PET laboratory, the time-of-flight estimate was placed on the wrong side of the midpoint of the line of response. The width of the distribution was tested and correct, but its direction was not.

\textbf{A state shared between stations.} In the MRI laboratory, echo-train and parallel-imaging settings could carry over into the scan time of a plain spin echo.

In each case the output looked plausible. Each error was corrected, and a check that would have detected it was added. The lesson is practical: check away from special values, check direction as well as size, and check that stations do not affect one another.

\section{Discussion}

Medical Physics Labs brings seven areas of medical physics into one format. The same station layout serves a decaying nucleus and a treatment plan, and ideas met in Foundations Lab return by name in the later laboratories. This continuity is the main difference from tools that treat one technique in depth.

The laboratories can be used in several ways. In a lecture, a teacher can open one station and change one slider in front of the class. In a practical session, students can answer the prediction question first, test their answer, and then explain the graph. For self-study, the guided tour gives an order. Because each laboratory is one file, it can be copied to a computer without internet access, and nothing needs installing.

The laboratories complement research codes such as GATE and do not replace them. A station shows in a moment how a result depends on a setting, with simplified physics. A Monte Carlo simulation gives a far more complete answer for a defined geometry. A student who has understood why the scattered dose falls behind a shield is better prepared to set up and question such a simulation.

Placing the physics checks inside the tool has a teaching purpose too. Students can see that a simulation is a claim that can be tested, and that agreement has a tolerance. Section~\ref{sec:errors} suggests, however, that checks written alongside the code share its blind spots. The comparison with an independent toolkit, on cases chosen after tuning, gave far more information about one model than its built-in checks did. Extending this kind of comparison to the other laboratories is the most useful next technical step.

\subsection{Limitations}

\begin{itemize}
\item \textbf{No independent review.} The physics has not yet had a systematic, independent review by physicists. The checks were written together with the code they test, so an error common to both could remain.
\item \textbf{No evidence on learning.} The laboratories have not been evaluated with students. We make no claim that they improve learning, or that they do so better than existing tools.
\item \textbf{Simplified models.} Many calculations use two dimensions, uniform materials or narrow beams. Echo Lab leaves out harmonic imaging and contrast bubbles. Scatter Lab illustrates how exposure changes with geometry and shielding. Its absolute dose estimates are approximate and have not been validated across the simulated conditions. In Beam Lab, the electrons in the MR-linac station are followed in two dimensions, which overestimates the effect of the magnetic field at low field strength.
\item \textbf{Reference comparison for one model only.} The detailed comparison with SpekPy covers the X-ray tube of Foundations Lab, and the model has not been validated against measurement. The fall of the beam towards the anode also depends on the filtration of the tube.
\item \textbf{Testing platform.} Automated tests were run in Chromium-based browsers at desktop and phone sizes. Other browsers have not been tested systematically.
\end{itemize}

The laboratories are for education only. They must not be used for clinical decisions, treatment planning, dose assessment or shielding design.

\subsection{Next steps}

Two studies would address the main gaps: a structured review of each laboratory by physicists working in that field, and a controlled classroom study with tests before and after use. Corrections and reports of errors are welcome through the public repository.

\section{Conclusion}

We built seven interactive laboratories that take a student from the atom to the treatment room in 150 stations. They are free, work in two languages and need no connection once downloaded. Their equations, sources, assumptions and physics checks are open to the user. A comparison with an independent toolkit supported one model for teaching and showed where it deviates. Expert review and classroom evaluation remain to be done.

\section*{Availability}

The laboratories are at \site{} and the source is at \repo, under a Creative Commons Attribution-NonCommercial~4.0 licence. This paper describes commit \texttt{90ff95a}. The script and results of the SpekPy comparison are provided as ancillary files.

\section*{Competing interests and funding}

The author declares no competing interests. This work received no funding.

\section*{Declaration on the use of AI}

Claude (Anthropic), a large language model, was used to assist this work under the direction of the author.

\appendix
\section*{Appendix: list of stations}

{\small\setlength{\parindent}{0pt}\setlength{\parskip}{5pt}
\textbf{Foundations Lab (18).} Inside the atom; Photons: one family; The nucleus; Decay, parent and daughter; Charged particles; Making X-rays; The anode heel effect; Three ways to lose a photon; Layer after layer; Distance; Counting is never exact; How a detector works; What ``dose'' means; What dose does to cells; The spinning magnet; Every shape is a sum of waves; What makes an image good; Where each idea leads.

\textbf{Coincidence Lab (37).} The PET/CT room; The patient is a source; The gamma camera room; The ticking nucleus; The short flight; Back to back; Stopping a photon; The coincidence; Time of flight; Lines into sinusoids; What the body absorbs; Unwanted coincidences; Filter, then smear; Guess and correct; Counting to SUV; Single photons; Lead buys direction; The Anger camera; Distance blurs; Choose your photopeaks; The camera orbits; One-sided attenuation; Model the physics; Dose from images; Imaging Y-90; Choose a scintillator; Light to signal; Timing the flash; Position and depth; Build a scanner; Scintillator or semiconductor; Anger camera engineering; CZT engineering; Build a camera; OSEM versus BPL; Compare images; Compare images.

\textbf{Attenuation Lab (18).} The CT room; The couch moves, the tube turns; The X-ray tube; Photons meet matter; A beam that hardens; The Hounsfield scale; Spin the gantry; Filtered backprojection; Noise costs dose; Artifacts and their fixes; Iterative reconstruction; How sharp is sharp?; Dose: CTDI, DLP, SSDE; Compare images; Choose a detector material; Integrating or counting; Two energies, two materials; Scatter and the grid.

\textbf{Resonance Lab (23).} The MRI room; Gradients around the patient; The precessing proton; A tiny majority; Tipping with RF; Free induction decay; The spin echo; Back to equilibrium: T1; Weighting with TR and TE; Gradient echo and the Ernst angle; Inversion: nulling a tissue; Fat and water; Selecting a slice; Position becomes frequency; Filling k-space; Field of view and wrap; Noise and SNR; Artifacts from k-space; Buying time; Compare images; The magnet; Gradients; RF coils and SAR.

\textbf{Echo Lab (17).} The scan room; Hold the probe; A wave in tissue; Where echoes come from; The sound fades; Mirrors and grains; The crystal; Steering without moving; From echoes to a picture; Sharp or blurred; The knobs; False pictures; Hearing the blood move; When the speed wraps round; A narrowed artery; Feeling stiffness from outside; Heat and bubbles.

\textbf{Scatter Lab (14).} The patient is the source; Distance; Tube side, detector side; Angulation; Patient size and table height; kVp and copper; Collimation and magnification; Pulse rate and runs; Ceiling-suspended shield; Table skirt and patient drape; Apron, collar, glasses; Hands near the beam; The whole team; A year of procedures.

\textbf{Beam Lab (23).} The treatment room; Inside the treatment head; Dose with depth; Shaping the beam; Choose your particle; How many monitor units?; Crossing beams; Lung and bone in the way; Let the computer plan; Why plan bigger than the tumour?; The treatment window; The source inside; A target that breathes; Did the machine do it?; Setting the dose of the machine; The bunker; The machines of today; One linac, four techniques; Same patient, other machine; Stereotactic: many thin beams; MR-linac: a beam in a magnet; Painting with protons; A new plan every day.
}

\end{document}